\documentclass[10pt,twocolumn,letterpaper]{article}
\usepackage[margin=0.76in,top=0.72in,bottom=0.75in,columnsep=0.23in]{geometry}
\usepackage{flushend}
\usepackage{amsmath,amssymb}
\usepackage[hidelinks]{hyperref}
\newcommand{\ls}{\ell_s}

\newcommand{\tr}{\operatorname{tr}}
\newcommand{\SO}{\mathrm{SO}}
\newcommand{\Spin}{\mathrm{Spin}}
\newcommand{\IA}{\mathrm{IA}}
\newcommand{\K}{\mathcal K}
\newcommand{\N}{\mathcal N}
\newcommand{\I}{\mathcal I}
\newcommand{\II}{\overline{\mathcal I}}

\newcommand{\LetterTitle}{
Nonperturbative M--Type IA String Duality:\\
Microscopic Black Holes and Quantum Entanglement}

\newcommand{\LetterAbstract}{
A Wilson line around the compact eleventh dimension in
Ho\v{r}ava--Witten (HW) theory breaks $E_8\times E_8$ to
$SO(16)\times SO(16)$. The twisted Kaluza--Klein (KK) modes
correspond to massive microscopic black holes in weakly
coupled Type IA. We construct a candidate gauge and
gravitational dressing on the eight-dimensional spin
manifold $\mathbb H P^2$, containing the nontrivial
four-cycle $\mathbb H P^1\simeq S^4$. An $SO(8)$ gauge
instanton, embedded in $SO(16)$ and satisfying generalized
self-duality on the flat reference geometry, carries fourth
Chern-character number $k_g=\pm1$. It induces a fractional
D0 charge $Q_{\rm D0}=k_g/2$ dissolved in the D8-brane stack,
matching the minimal twisted KK charge. Witten's gauge-soliton
mechanism motivates spinorial charges, analogous to heterotic
worldsheet gauge fermion zero modes. The fractional D0--D8
Clifford realization yields Cartan charges $Q_a=\pm\frac12$,
$a=1,\ldots,8$, and $2^7=128$ states after the chirality
condition. The positive bosonic part of the off-shell Type IA pair
correlator has a static $1/R^9$ remnant in both massless
NS--NS and R--R closed-string sectors, suggesting an
eleven-dimensional origin for the gravitational dressing.
We propose simultaneous gravitational instanton--anti-instanton
nucleation at the two massive sources through localized
spatial topology changes. The Pontryagin number
$n_{\cal R}=\pm1$ and magnetic four-form flux $Q_G=n_{\cal R}/2$
on $\mathbb H P^1$ obey the HW boundary conditions and shifted
M-theory flux quantization. A coherent symmetric superposition
of the conjugate dressings describes a pure, maximally
entangled joint black-hole state.
}
\begin{document}
\twocolumn[\begin{center}
{\Large\bfseries \LetterTitle\par}\vspace{0.7em}
{\large Shyamoli Chaudhuri\par}\vspace{0.2em}
{\small Physics/Science Department, Quinsigamond Community College, Worcester, MA 01606\par}
\vspace{0.65em}
\begin{minipage}{0.90\textwidth}\small\LetterAbstract\end{minipage}
\end{center}\vspace{1em}]

Ho\v{r}ava and Witten (HW) \cite{HW95} identified the common eleven-dimensional strong-coupling origin of the Type IA and $E_8\times E_8$ heterotic strings. In coordinates $X^0,\ldots,X^{10}$, the background is
\begin{equation}
 \mathbb R^{1,8}\times S^1/{\mathrm Z}_2 \times S^1, 
 \label{eq:space}
\end{equation}
where $R_{10}$ is the proper circle radius, $\pi R_9$ the proper interval length, and $\ell_{11}$ the eleven-dimensional Planck length. The two fixed planes support ten-dimensional HW gauge sectors. Reduction on $X^{10}$ gives the symmetric Type IA orientifold with eight physical D8-branes at each O8-plane and constant dilaton. We call this embedding M--Type IA. The HW interchange (their Eq.~(3.6), in our relabelled coordinates) is
\begin{equation}
 R_9=R'_{10},\qquad R_{10}=R'_9.
 \label{eq:swap}
\end{equation}
Together with the circle T-dualities and Wilson line of HW, this relates the two theories through the compactified $\Spin(32)/\mathbb Z_2$ heterotic and Type I descriptions. HW Eq.~(4.6) gives
\begin{equation}
 g_{E_8}=(R_9/\ell_{11})^{3/2},\qquad
 g_{\IA}=(R_{10}/\ell_{11})^{3/2}.
 \label{eq:HWcouplings}
\end{equation}
For $R_9\gg\ell_{11}$ and $R_{10}\ll\ell_{11}$, the compactified $E_8\times E_8$ heterotic description is strongly coupled and Type IA is weakly coupled. The spectra in HW Eqs.~(4.15)--(4.16) provide independent evidence for the identification:
\begin{equation}
 M_{\IA}^2=\frac{\tilde m^2}{g_{\IA}^2}+\tilde n^2 R_{\IA}^2, \quad 
 M_{E_8}^2=\frac{\tilde m^2}{R_{E_8}^2}+\tilde n^2 R_{E_8}^2.
 \label{eq:dualspectra}
\end{equation}
Here masses and radii $R_{\IA},R_{E_8}$ are in their respective string units. Perturbative heterotic twisted KK modes appear as nonperturbative, gauge-charged microscopic black holes in weakly coupled Type IA.
The Wilson line on $X^{10}$ breaks the gauge algebra on each wall, $\mathbf{248}=\mathbf{120}\oplus\mathbf{128}$, with antiperiodic spinor modes of momentum $p_{10}=(n+1/2)/R_{10}$, $n\in\mathbb Z$. HW Eq.~(4.13) gives the eleven-dimensional mass formula
\begin{equation}
 M_{11}^2=\frac{\tilde m^2}{R_{10}^2}
 +\frac{\tilde n^2 R_9^2 R_{10}^2}{\ell_{11}^6},
 \label{eq:HWmass}
\end{equation}
where $\tilde m$ is the shifted KK number, $\tilde n$ the membrane wrapping number, and mass and radii are dimensionful. For $\tilde n=0$, $\tilde m=\pm1/2$ (DGG \cite[Eqs.~(4.1)--(4.4)]{DGG}), the minimal spinor states have mass $M_s=1/(2R_{10})=1/(2g_{\IA}\ls)$, using $R_{10}=g_{\IA}\ls$, $\ls=\sqrt{\alpha'}$. At fixed $\ls$, the mass gap vanishes as $g_{\IA}\to\infty$, the circle decompactifies and the parent boundary $E_8$ symmetry is restored. 

Consider a curved D8-brane spatial reference geometry $\mathbb H P^2$, a compact eight-dimensional spin manifold replacing flat $\mathbb R^8$. Let $q_a=x_a^0+ix_a^1+jx_a^2+kx_a^3$, $a=0,1,2$, be homogeneous quaternionic coordinates with $i^2=j^2=k^2=ijk=-1$, not all zero. Identifying $(q_0,q_1,q_2)$ with $(q_0s,q_1s,q_2s)$ for any nonzero quaternion $s$ reduces twelve real coordinates to eight. The subspace $q_0=0$ is the quaternionic projective line $\mathbb H P^1\simeq S^4$, a nontrivial four-cycle $\Sigma_4$. Its complement, parametrized by $(q_1q_0^{-1},q_2q_0^{-1})$, is $\mathbb H^2\simeq\mathbb R^8$. Mapping the entire $\mathbb H P^1$ to the point at infinity of compactified $\mathbb R^8$ defines a degree-one map
\begin{equation}
 f:\mathbb H P^2\longrightarrow S^8,\qquad
 f(\mathbb H P^1)=\{\infty\}.
\end{equation}
The gravitational geometry remains unchanged. Given the $SO(8)$ instanton bundle $U$ on $S^8$, assign to each $x\in\mathbb H P^2$ the gauge fiber of $U$ at $f(x)$. The resulting bundle $f^*U$ embeds in $SO(16)$. Since the four-cycle maps to one point, this gauge bundle is trivial on $\mathbb H P^1$, while its fourth Chern-character number is preserved:
\begin{equation}
 \begin{aligned}
 \int_{\mathbb H P^1}\operatorname{ch}_2(f^*U)&=0,\\
 \int_{\mathbb H P^2}\operatorname{ch}_4(f^*U)
 &=\int_{S^8}\operatorname{ch}_4(U)=k_g.
 \end{aligned}
\end{equation}
The gauge instanton thus leaves the gravitational Pontryagin class and HW flux condition unaltered. The joint reference configuration is characterized by
\begin{equation}
 \begin{aligned}
 k_g&=\frac{1}{4!(2\pi)^4}\int_{\mathbb H P^2}\tr_{16}F^4,\\
 n_{\cal R}&=\int_{\mathbb H P^1}\Lambda,\qquad
 Q_G=\frac{1}{2\pi}\int_{\mathbb H P^1}G_4 .
 \end{aligned}
 \label{eq:jointcharges}
\end{equation}
Here $F$ is the Hermitian curvature of the $SO(8)$ block $f^*U$ (zero in its complement), $F^4=F\wedge F\wedge F\wedge F$, and $G_4$ is the modified HW four-form field strength in M-theory flux units. For spacetime curvature $\mathcal R$ in the real antisymmetric vector-matrix convention, $p_1=-\tr(\mathcal R\wedge\mathcal R)/(8\pi^2)$ and $\Lambda=p_1/2$. The total Pontryagin class is $p(\mathbb H P^2)=(1+u)^6/(1+4u)$, truncated to degree eight, with $u$ the integral degree-four cohomology generator. In the reference orientation,
\begin{equation}
 \int_{\mathbb H P^1}u=\int_{\mathbb H P^2}u^2=1,\qquad
 p_1=2u,\quad p_2=7u^2.
 \label{eq:HPclasses}
\end{equation}
Witten's shifted flux quantization \cite{WittenFlux} requires $Q_G-n_{\cal R}/2\in\mathbb Z$. The minimal positive assignment is
\begin{equation}
 (k_g,n_{\cal R},Q_G)=(1,1,\tfrac12).
 \label{eq:jointassignment}
\end{equation}
The signs of the gauge and gravitational charges need not be correlated. This specifies a candidate topology, not a full solution of the eleven-dimensional (or 10D) field equations.

Embed the instanton in the first $SO(8)$ of
$SO(8)\times SO(8)\subset SO(16)$.
The adjoint gauginos in $(\mathbf8_v,\mathbf8_v)$
couple to the instanton and carry vector charge under
the complementary $SO(8)$. For the rank-eight gauge
bundle $U$, $\not D_U=\gamma^i(\partial_i - iA_i)$ is the
Dirac operator coupled to the hermitian instanton gauge potential
$A_i$, with the spin connection included on $S^8$.
The index theorem gives
\begin{equation}
 \operatorname{ind}\not D_U=N_+-N_-
 =\int_{S^8}\operatorname{ch}_4(U)=k_g,
\end{equation}
where $N_\pm$ count the fermionic zero modes of
opposite eight-dimensional chirality. An odd index gives an odd
number of real zero-mode vectors of the complementary
$SO(8)$. Their Clifford quantization produces a minus
sign under a $2\pi$ gauge rotation, establishing
spinorial character through Witten's gauge-soliton
mechanism \cite{WittenK}.
The HW spectrum identifies the minimal chiral
spinorial multiplet of the parent gauge group as
the $\mathbf{128}$, whose decomposition is
\begin{equation}
 \mathbf{128}_+
 =(\mathbf8_s,\mathbf8_s)\oplus
  (\mathbf8_c,\mathbf8_c).
\end{equation}
In its Clifford realization, eight complex fermionic
collective coordinates $b_a$, equivalently sixteen
real coordinates, give the Cartan charges
\begin{equation}
 Q_a=b_a^\dagger b_a-\frac12=\pm\frac12,
 \qquad a=1,\ldots,8.
\end{equation}
The $2^8=256$ states split into two chiral
multiplets, with the HW chirality condition selecting
the $2^7=128$ states. We propose that quantization
of the spacetime gaugino zero modes together with
the gauge-orientation collective coordinates of the
$SO(8)$ instanton realizes the ${\bf 128}$ spinor multiplet, in direct
analogy with the heterotic worldsheet gauge fermions.

Our physical argument for the gauge instanton above begins by noting that the massive $\mathbf{128}$ particle disturbs the Yang--Mills vacuum on the coincident D8--O8 stack, giving rise to a spatial gauge instanton bound to its worldhistory. The eight physical D8-branes and their eight images support the $SO(16)$ gauge field. Far from the core, the field is asymptotically pure gauge, with angular transition function $U_{\rm g}:S^7\to SO(8)\subset SO(16)$ and winding classified by $\pi_7(\SO(16))=\mathbb Z$. Witten's Type I gauge string on $S^8$ and spinorial gauge soliton on $S^9$ \cite{WittenK} motivate this adaptation to the D8-brane. The familiar four-dimensional self-duality condition $F_{\mu\nu}=\pm\frac12\epsilon_{\mu\nu\rho\sigma}F^{\rho\sigma}$ generalizes to eight dimensions \cite{GKS}:
\begin{equation}
 F\wedge F=\pm *_8(F\wedge F)
 \label{eq:8Dselfduality}
\end{equation}
The $SO(8)$ instanton minimizes the quartic gauge-field functional
\begin{equation}
 S_4=\int d^8x\,|F\wedge F|^2
\end{equation}
at fixed fourth Chern-character number,
\begin{equation}
 k_g=\frac{1}{4!(2\pi)^4}
 \int_{S^8}\tr_8(F\wedge F\wedge F\wedge F)
 =\pm1
\end{equation}
for the minimal sectors. Quartic field-strength interactions arise naturally in the D8 Dirac--Born--Infeld action at order $\alpha'^2$ relative to quadratic Yang--Mills; stability under the full effective action is not assumed. 

It should be noted that the same fourth Chern character induces D0 charge
through the D8 Wess--Zumino coupling \cite{GHM},
\begin{equation}
 S_{\rm WZ}\supset
 \frac{\mu_8(2\pi\alpha')^4}{4!}
 \int C_1\wedge\tr_{16}F^4,
\end{equation}
where $\mu_8$ is the D8 R--R charge and $C_1$
the R--R one-form potential. Integration over the eight
spatial dimensions gives a dissolved D0 charge localized
in the gauge instanton core. In covering-space units
the induced charge is $k_g$, whereas a mobile bulk
D0 and its image carry charge two. Thus
$Q_{\rm D0}=k_g/2$ in physical bulk units, matching
the minimal twisted HW KK charge and the fractional
D-particle assignment of DGG \cite{DGG}. This gives a beautiful connection in our construction: 
the fourth Chern-character number simultaneously controls the spinorial nature of the gauge dressing, through the Dirac index, and the induced D0 charge, through the Wess--Zumino coupling.
Conjugate particles have $k_g=+1,-1$, with zero net
gauge topological charge. Curvature-dependent
Wess--Zumino contributions are examined in the Appendix.

The instanton mass distribution also sources gravitational
curvature. For core size $a$, using
$G_{10}M_s\sim g_{\IA}\ls^7$, the metric disturbance
and tidal curvature scale as
\begin{equation}
 h\sim g_{\IA}\left(\frac{\ls}{a}\right)^7,\qquad
 \mathcal R_{\rm core}\sim
 \frac{g_{\IA}}{\ls^2}\left(\frac{\ls}{a}\right)^9.
 \label{eq:corescaling}
\end{equation}
For $a\sim\ls$, motivated by Witten's gauge-soliton
argument \cite{WittenK}, both $h$ and
$\alpha'\mathcal R_{\rm core}$ are of order $g_{\IA}$.
Thus the exterior can be weakly curved at
$g_{\IA}\ll1$ despite the large mass. These estimates characterize the weak-field gravitational
backreaction of the massive gauge soliton, rather than
the intrinsic curvature of the topologically nontrivial
gravitational instanton core.

Consider the off-shell propagator of Cohen, Moore, Nelson and Polchinski \cite{CMNP}, extended to a pair of finite-sized image loops by Chaudhuri and Novak (CN) \cite{CN}. The curves $C_1,C_2$ are Euclidean worldhistories of conjugate massive spinor particles on the same D8 stack, separated by ${\bf R}$ in its eight spatial directions ($R=|{\bf R}|$). Their normalized gauge singlet is $|S\rangle=\frac1{\sqrt{128}}\sum_{i=1}^{128}|i\rangle\otimes|\bar i\rangle$, and the Wilson loops are ${\cal W}(C_i)={\cal P}\exp(i\int_{C_i} A^a T^a)$. The leading metric coupling is $\delta S_{{\rm BH},i}=(M_s/2)\int_{C_i}d\tau\,h_{\tau\tau}$, with $\tau$ Euclidean time and $h_{\tau\tau}$ the perturbation on history $C_i$. Before reduction the minimal twisted KK mode is massless on the HW boundary: its energy is $|p_{10}|$. The two KK signs have identical energy density and compact stress but opposite momentum flow. The boundary gauge stress couples to bulk gravity \cite{HW96,DGG}. For $\ls\ll R\ll R_9$ the metric disturbance is $G_{10}M_s/R^7\sim g_{\IA}(\ls/R)^7$, and the dimensionless D8 Yang--Mills coupling scales as $g_{\IA}(\ls/R)^5$. These permit weak-coupling long-distance calculations. It should be noted that the HW Bianchi identity \cite{HW96} also permits a curvature-induced four-form response. We propose that these persistent source histories probe simultaneous neutral Euclidean gravitational instanton--anti-instanton fluctuations $\I,\II$. Their fluctuating charges are $n_{\cal R},Q_G$, distinct from the persistent gauge charge. A smooth metric perturbation of flat space cannot create the nontrivial Pontryagin cycle. Instead, remove an eight-ball $B^8$ from $\mathbb H P^2$ and join its $S^7$ boundary to the asymptotically flat D8 spatial exterior, retaining the four-cycle $\mathbb H P^1$ in the core. The oppositely oriented core $\overline{\mathbb H P^2}$ with oppositely marked four-cycle gives $n_{\cal R}=-1$, versus $+1$ for the instanton. The signature
\begin{equation}
 \sigma(\mathbb H P^2)=\frac1{45}\int_{\mathbb H P^2}(7p_2-p_1^2)=1
 \label{eq:signature}
\end{equation}
changes sign under orientation reversal. A single core cannot nucleate from flat space through a smooth oriented cobordism with fixed exterior, but the pair has zero total signature. An explicit candidate topology and its HW flux and charge-balance checks are given in the Appendix. 

Thus, the two gravitationally dressed microscopic black-hole states are
\begin{equation}
\begin{aligned}
 |\mathrm{BH}_{\I}\rangle
 &=|\mathrm{BH};n_{\cal R}=1,Q_G=\tfrac12\rangle,\\
 |\mathrm{BH}_{\II}\rangle
 &=|\mathrm{BH};n_{\cal R}=-1,Q_G=-\tfrac12\rangle.
\end{aligned}
\end{equation}
For coherent symmetric preparation, the joint state is
\begin{equation}
\begin{aligned}
 |\Psi_{\rm BH}\rangle=\frac1{\sqrt2}\big(&
 |\mathrm{BH}_{\I}\rangle_L|\mathrm{BH}_{\II}\rangle_R\\
 +{}&
 |\mathrm{BH}_{\II}\rangle_L|\mathrm{BH}_{\I}\rangle_R
 \big).
\end{aligned}
\end{equation}
Here $L,R$ denote spatial positions on the same stack. This pure state is maximally entangled in the two topological modes, with $\rho_L=\rho_R=\mathbf1/2$ and entanglement entropy $S_L=S_R=\ln2$, and not from the entire gauge and gravitational Hilbert space. The internal entanglement entropy originates in the blackhole gravitational dressing arising from nontrivial topology, and is distinct from the Bekenstein--Hawking entropy derived from BPS bound-state degeneracy by Strominger and Vafa \cite{SV96}. The precise connection to black-hole entropy remains to be clarified.

Normalize the massive-particle kernel with standard annulus measure $dl/l$ by matching to the Newton interaction \cite{CN}. 
For $\ls\ll R\ll R_9$, the two massive sources follow Euclidean worldhistories
on the same D8-brane stack, separated by a spatial
distance $R$ parallel to the branes. Their gravitational
instanton dressings are correlated at equal Euclidean time.
For $\ls\ll R\ll R_9$, the Newton interaction probes
nine spatial bulk dimensions. Reflection symmetry across
the O8-plane doubles the even gravitational propagator
relative to that of unbounded ten-dimensional spacetime.
Matching the massive particle kernel, with the 10D Einstein-Hilbert action, gives the normalized potential for graviton exchange,
\begin{equation}
 V_{\rm BH}(R)
 =- \frac{16 \pi G_{\rm N}^{(10)} M_s^2}{8\Omega_8 R^7} = -\frac{105\pi^3}{8}  \frac{\alpha'^3}{R^7}.
 \label{eq:newton}
\end{equation}
where Newton's gravitational constant, $16\pi G_{\rm N}^{(10)} =(2\pi)^7g_{\IA}^2\alpha'^4$, and $\Omega_8=32\pi^4/105$ is the unit eight-sphere area. Substituting $M_s=1/(2g_{\IA}\ls)$ cancels the coupling dependence at fixed $\ls$.
The uncompactified eleven-dimensional Euclidean Green function, restricted to equal $X^0,X^9,X^{10}$, is $G_{11}(R)=\Gamma(9/2)/(4\pi^{11/2}R^9)$. This motivates an eleven-dimensional interpretation of the equal-time event kernel obtained by inverting the CN worldhistory integral (Appendix). With the usual convention for the Minkowski amplitude as shown in the appendix, a Wick rotation gives $V=-\K$ for a positive connected Euclidean exchange. Both conjugate topological assignments,
$(\I_L,\II_R)$ and $(\II_L,\I_R)$, have the same diagonal massless exchange limits in the positive bosonic open-NS and closed-(NS-NS + R-R) channels of the equal-time correlator:
\begin{equation}
\begin{aligned}
 V_{\rm open} (R)&\sim-\frac{16 {\cal N} }{2R},\
 V_{\rm closed} (R)&\sim-\frac{1680 {\cal N} \pi^4\alpha'^4}{R^9},
\end{aligned}
\label{eq:bosonicnumerator}
\end{equation}
for $R\ll\ls$ and $R\gg\ls$, respectively. Their normalizations are determined by the factor $\N=7/128$ fixed by
matching to the Newton potential.  The result in the open string channel has a simple explanation. The HW membrane strip of tension $T_{M2}$ wrapping $X^{10}$ and spanning $R$ reduces to a stretched Type IA open string \cite{HW95}, with mass
\begin{equation}
 M_{M2}=2\pi R_{10}R T_{M2}
 =\frac{R_{10}R}{2\pi\ell_{11}^3}
 =\frac{R}{2\pi\alpha'}.
\end{equation}
Thus the open-channel kernel scales as the inverse wrapped-membrane mass. The eleven-dimensional metric and three-form yield the NS--NS ($35+28+1$) and R--R ($56+8$) massless bosons. The gauge-induced D0 charge couples to the R--R one-form, while the gravitational four-form flux motivates the three-form magnetic response. It is interesting that the boundary-reparametrization-invariant measure for the path integral supplies an extra factor $l$ in the equal-time kernel, relative to the matched massive particle kernel. At constant matched residues, differentiation of the common Gaussian gives
\begin{equation}
 \K^{(\pm)}_{I\bar I}(R)=-2\pi\alpha'\partial_{R^2}
 \K_{\rm BH}(R).
 \label{eq:measureidentity}
\end{equation}
With $\K_{\rm BH}=-V_{\rm BH}$, Eq.~\eqref{eq:newton} fixes the attractive closed-channel Minkowskian potential,
\begin{equation}
 V^{(\pm)}_{\rm closed}(R)
 =-\frac{735\pi^4\alpha'^4}{8R^9}.
 \label{eq:count}
\end{equation}
The explicit tunneling saddle as a solution of the M--Type IA theory field equations remains to be determined. Finite-momentum on-shell vertex insertions in the pair correlator, following the semi-off-shell formulation of Cohen, Moore, Nelson and Polchinski \cite{CMNP87}, could probe their microscopic gauge, gravitational, and R--R form factors.

\par\medskip
\noindent\textbf{Acknowledgments}
\par\smallskip
\noindent I would like to acknowledge E. Witten for inspiring this work. Rereading his earlier papers helped me resolve the gaps in my understanding of the physical interpretation of results from my earlier research in collaboration with Y. Chen and E. Novak, including Ref. [5], and pointed me toward the mathematical tools that enabled me to bring the present work to completion.

\par\medskip
\noindent\textbf{AI Use Disclosure}
\par\smallskip
\noindent This work was developed through extensive interactive 
research assistance using ChatGPT (OpenAI, primarily GPT-6.2 Sol, 
with high reasoning effort). The AI assisted with mathematical 
derivations, exploration of candidate physical constructions, 
consistency checks, literature examination, and manuscript 
preparation. The author formulated the research questions, selected 
and directed the lines of mathematical reasoning, and 
determined which approaches to pursue or abandon. 
The author also determined the organization, physical 
emphasis, and presentation of the manuscript, 
extensively rewriting and revising AI-assisted drafts, 
and reviewing and checking the resulting arguments 
and calculations. The author retains 
full responsibility for the scientific content, conclusions, 
and any errors in this work.

\appendix
\setcounter{equation}{0}
\renewcommand{\theequation}{A\arabic{equation}}
\renewcommand{\theHequation}{appendix.\arabic{equation}}
\section{Appendix: Off-shell Pair Correlator in Type IA}
\label{app:cn_full}

For same-stack image curves $C_1,C_2$, let $u$ be the rapidity, $v=\tanh u$, and $l$ the open-channel modulus. The classical saddle of the path integral for sources in relative motion is
\begin{equation}
 S_{\rm IA}(l,x_0^0)=\frac{l}{2\pi\alpha'}
       [R^2+v^2(x_0^0)^2],\quad r^2=R^2+v^2(x_0^0)^2.
\end{equation}
The Euclidean boundary-reparametrization-invariant amplitude of Eqs.~(49)--(53) of CN \cite{CN}, with the common Minkowski phase stripped off, is
\begin{equation}
\begin{aligned}
 \mathcal A_E (R,u)&=\N\int_0^\infty dl\,e^{-R^2 l /(2\pi\alpha')}
 \frac{S(l,u)}{\eta^9(il)\Theta_{11}(ul/\pi,il)},\\
 S(l,u)&=\Theta_3^3(0,il)\Theta_3(ul/\pi,il)\\
 &\quad-\Theta_4^3(0,il)\Theta_4(ul/\pi,il)\\
 &\quad-\Theta_2^3(0,il)\Theta_2(ul/\pi,il).
\end{aligned}
\label{eq:cnpath}
\end{equation}
This signed supersymmetric trace is the baseline. The real theta convention gives $\Theta_{11}(ul/\pi,il)\sim2e^{-\pi l/4}\sin(ul)$ at large $l$; the odd static structure vanishes in this one-rapidity case. The normalization $\N$ is that of the Letter.

With $x_0^0$ the common Euclidean time of the sources, not the relative time, define
\begin{equation}
 \mathcal A_E(R,u)=\int_{-\infty}^{\infty}dx_0^0\,\K(r,u),
 \label{eq:cndef}
\end{equation}
and use
\begin{equation}
 \int_{-\infty}^{\infty}dx_0^0\,
 e^{-lv^2(x_0^0)^2/(2\pi\alpha')}
 =\frac{\sqrt{2\pi^2\alpha'}}{v\sqrt l}.
\end{equation}
Inverting the relation gives an expression for the geometrical kernel $\K(r,u)$ \cite{CN}. Writing $b=R^2/(2\pi\alpha')$, we obtain:
\begin{equation}
\begin{aligned}
 \K(R,u)&=\frac{2\N}{\sqrt{8\pi^2\alpha'}}
 \int_0^\infty dl\,v\sqrt l\,e^{-bl}\\
 &\qquad\times\frac{S(l,u)}{\eta^9(il)\Theta_{11}(ul/\pi,il)}.
\end{aligned}
\label{eq:cneff}
\end{equation}
Only after inversion take the static limit, $v/\sin(ul)\to1/l$, with no change of measure.

For $l\gg1$, the massless open-channel contribution was computed in \cite{CN},
\begin{equation}
\begin{aligned}
 \K_{\rm open} (R,u)&=
 \frac{\N}{\sqrt{8\pi^2\alpha'}}\int_0^\infty dl\,
 \sqrt l\,e^{-bl}\frac{v}{\sin(ul)}\\
 &\quad\times[12+4\cos(2ul)-16\cos(ul)].
\end{aligned}
\end{equation}
The tachyonic terms cancel; for $u\ll b\ll1$ the square bracket is $2(ul)^4+O((ul)^6)$. Hence
\begin{equation}
 \K_{\rm open} =
 \frac{2\N\Gamma(9/2)(2\pi\alpha')^{9/2}}
 {\sqrt{8\pi^2\alpha'}}\frac{u^4}{R^9}.
\end{equation}
The isolated NS massless residue is $16$. The static remnant of the open kernel therefore takes the form
\begin{equation}
\begin{aligned}
 \K_{\rm open} (R)& =
 \frac{ 16 \N }{\sqrt{8\pi^2\alpha'}}
 \int_0^\infty\frac{dl}{\sqrt l}\,e^{-bl}
 =\frac{16 \N }{2R}.
\end{aligned}
\end{equation}

For the closed channel let $t=1/l$. The theta argument becomes $-iu/\pi$ and $\Theta_4\leftrightarrow\Theta_2$. The Gaussian factors from the numerator and denominator cancel, and their ratio supplies $t^{-3}$. Together with $dl\sqrt l\to dt\,t^{-5/2}$ this yields
\begin{equation}
\begin{aligned}
 \K (R,u)&=\frac{2\N}{\sqrt{8\pi^2\alpha'}}
 \int_0^\infty dt\,t^{-11/2}e^{-b/t}v\\
 &\quad\times\frac{\widetilde S(t,u)}
 {\eta^9(it)i\Theta_{11}(-iu/\pi,it)},\\
 \widetilde S(t,u)&=\Theta_3^3(0,it)\Theta_3(-iu/\pi,it)\\
 &\quad-\Theta_2^3(0,it)\Theta_2(-iu/\pi,it)\\
 &\quad-\Theta_4^3(0,it)\Theta_4(-iu/\pi,it).
\end{aligned}
\end{equation}
The signed massless closed-channel character is
\begin{equation}
\begin{aligned}
 \K_{\rm closed} (R,u) &\simeq
 \frac{\N}{\sqrt{8\pi^2\alpha'}}
 \int_0^\infty dt\,t^{-11/2}e^{-b/t}
 \frac{v}{\sinh u}\\
 &\quad\times[12+4\cosh(2u)-16\cosh u].
\end{aligned}
\end{equation}
The signed result is $O(u^4/R^9)$ at long distances, with no static or quadratic-velocity terms. With the positive residues $16$ from NS--NS and $16$ from R--R, we get 
\begin{equation}
\begin{aligned}
 \K_{\rm closed}(R)&\simeq
 \frac{\N}{\sqrt{8\pi^2\alpha'}}
 \int_0^\infty dt\,t^{-11/2}e^{-b/t}\,[16+16]\\
 &=\frac{1680\N\pi^4\alpha'^4}{R^9}.
\end{aligned}
\label{eq:clapp}
\end{equation}
To relate the kernels to potentials, we perform a Wick rotation $dt_{\rm time}=-i\,d\tau$. Thus, $\mathcal A_M=-i\int dt_{\rm time}\,V$ gives $\mathcal A_E=-\int d\tau\,V$, yielding the signs in Eq.~\eqref{eq:bosonicnumerator} for the matched diagonal kernels.

\subsection{Euclidean Interpolation and HW flux quantization}

We examine the compatibility of the simultaneous
gravitational instanton--anti-instanton nucleation on
a single D8-brane stack with the global geometry of
HW theory. First, we construct a candidate Euclidean
interpolation between the initially flat spatial
topology and the paired curved cores, preserving
the asymptotically flat exterior. Extending this
geometry along the HW interval and the compact
$X^{10}$ circle requires compatible magnetic
four-form flux and gauge bundles on both HW
boundaries, although the massive particles reside
on only one boundary. We then examine the induced
electric charges of the gravitational dressing.

Take the product of the punctured $\mathbb H P^2$ with Euclidean time $[0,1]$ and remove an interior nine-ball. The resulting nine-dimensional spin manifold has incoming boundary $-S^8$ (compactified flat space) and outgoing boundary 
$\mathbb H P^2$ $\#$ $ \overline{\mathbb H P}^2$, the two oppositely oriented punctured cores joined along $S^7$. Here $\#$ denotes the oriented connected sum, obtained by removing an
eight-ball from each manifold and identifying the resulting $S^7$ boundaries, while $\overline{\mathbb H P^2}$ denotes the quaternionic
projective plane with reversed orientation. The resulting spin manifold $\mathbb H P^2$ $\#$ $\overline{\mathbb H P^2}$ has vanishing signature
$\sigma=0$ and fourth Betti number $b_4=2$, retaining the two nontrivial four-cycles with opposite self-intersection numbers.
Removing a tube joining the incoming and outgoing boundaries allows gluing to the fixed asymptotically flat exterior. Reversing this joint history annihilates the pair; the fourth Betti number changes as $0\to2\to0$. A common integral degree-four cohomology class on the interpolating manifold restricts to the two oppositely marked four-cycles. Extend the geometry along the HW interval and $X^{10}$ circle. With $w(V_1),w(V_2)$ the integral degree-four gauge classes of the respective HW boundary bundles (D8brane stack bundles) in a common orientation, the HW flux conditions are \cite{WittenFlux}
\begin{equation}
 \begin{aligned}
 \relax [G_4/(2\pi)]_{0^+}&=w(V_1)-\Lambda/2,\\
 [G_4/(2\pi)]_{\pi R_9^-}&=\Lambda/2-w(V_2).
 \end{aligned}
 \label{eq:HWflux}
\end{equation}
Continuous magnetic flux without interior magnetic sources requires $w(V_1)+w(V_2)=\Lambda$. For both particles on the stack at $X^9=0$, choose
\begin{equation}
 \begin{aligned}
 w(V_1)&=\Lambda,\qquad w(V_2)=0,\\
 [G_4/(2\pi)]&=\Lambda/2,\qquad
 Q_G=n_{\cal R}/2.
 \end{aligned}
 \label{eq:continuousflux}
\end{equation}
For the gravitational dressing, realize $V_1$ by the real rank-four quaternionic line bundle in $SO(16)$ with twelve trivial directions. Its classes are $p_1(V_1)=2u$, $p_2(V_1)=u^2$ and $w(V_1)=u$. It extends over the interpolating manifold, trivially on the incoming $S^8$. To add the particle's gauge soliton on the reference core, replace eight trivial directions by $f^*U$, adding $k_g$ to the fourth Chern-character number without changing $w(V_1)$. On the other stack exchange the boundary assignments, leaving the asymptotic $SO(16)\times SO(16)$ symmetry unchanged. There is no interior magnetic flux jump; the pair is neutral in $(n_{\cal R},Q_G)$.

Next, we consider the induced electric charges. On the closed reference geometry $\mathbb H P^2$, the electric M2-brane tadpole condition
\cite[Sec.~3]{WittenFlux} is satisfied:
\begin{equation}
 \frac12\int_{\mathbb H P^2}(G_4/2\pi)^2
 =\frac1{48}\int_{\mathbb H P^2}
 (p_2-\Lambda^2)=\frac18.
 \label{eq:elcheck}
\end{equation}
Both integrals reverse sign on $\overline{\mathbb H P^2}$.
For trivial normal curvature and $B_2=0$, the degree-eight D-brane and O-plane gravitational Wess--Zumino factors integrate on $\mathbb H P^2$ to $-1/1152$ and $1/576$. Eight physical D8-branes and an O8-plane of charge $-8$ give $-1/48$ per stack in bulk D0 units. The quaternionic gauge bundle contributes
\begin{equation}
 \frac12\int_{\mathbb H P^2}
 \left[\operatorname{ch}_4(V_1)
 -\frac{p_1}{48}\operatorname{ch}_2(V_1)\right]
 =\frac1{24},
\end{equation}
using $\operatorname{ch}_2(V_1)=2u$ and $\operatorname{ch}_4(V_1)=u^2/6$. The dressing's induced D0 charge vanishes, $-2/48+1/24=0$ \cite{GHM,OrientifoldWZ}; the additional $SO(8)$ soliton supplies the relative particle charge $k_g/2$. These are reference-cycle checks, not a complete anomaly, field-equation or Page-charge calculation for the joint history.

\end{document}